\documentclass{article}

\usepackage{microtype}
\usepackage{graphicx}
\usepackage{subfigure}
\usepackage{booktabs} 
\usepackage{balance}

\usepackage{hyperref}
\usepackage{url}
\usepackage{wrapfig}
\usepackage{xspace}
\usepackage[normalem]{ulem}

\usepackage[table]{xcolor}
\newcommand{\mypara}[1]{\noindent\textbf{#1.}}

\newcommand{\framework}{\textsc{TimbreTrace}\xspace}

\usepackage[accepted]{icml2025}

\usepackage{amsmath}
\usepackage{amssymb}
\usepackage{mathtools}
\usepackage{amsthm}

\usepackage[capitalize,noabbrev]{cleveref}

\theoremstyle{plain}

\theoremstyle{definition}

\theoremstyle{remark}

\usepackage[textsize=tiny]{todonotes}

\icmltitlerunning{Who Is AI Singing As? Singer-Timbre Misuse Detection in AI Music}

\begin{document}

\twocolumn[
\icmltitle{Who Is AI Singing As? Singer-Timbre Misuse Detection in AI Music}



\icmlsetsymbol{equal}{*}

\begin{icmlauthorlist}
\icmlauthor{Xiaoyi Chen}{equal,yyy,comp}
\icmlauthor{Yitong Guo}{equal,yyy}
\icmlauthor{Haixu Tang}{yyy}
\icmlauthor{Hanqing Guo}{yyy}
\end{icmlauthorlist}

\icmlaffiliation{yyy}{Indiana University Bloomington, Bloomington, USA}
\icmlaffiliation{comp}{Microsoft, Redmond, USA}

\icmlcorrespondingauthor{Hanqing Guo}{guohan@iu.edu}


\vskip 0.3in
]



\printAffiliationsAndNotice{\icmlEqualContribution} 

\begin{abstract}
AI-generated music can imitate the vocal identity of real singers, raising a question beyond DeepFake detection: \emph{who is AI singing as?} 
We study this problem as \textbf{real--synthetic singer verification} and identify a substantial \textbf{identity gap}: pretrained speaker-verification models that perform well on real singing can fail severely on synthetic vocals. To study this gap, we develop \framework{}, which adapts pretrained speaker-verification models using mixed real--synthetic supervision. Our analysis shows that pretrained models can retain source-singer characteristics even when converted vocals are perceived as the intended target singer, while post-training shifts representations toward the target singer and improves real--synthetic verification. We evaluate how these gains transfer to Zero-day AI Songs. These results highlight the real--synthetic singer-identity gap as a challenge for singer verification and show that real--synthetic supervision can markedly reduce it.
\end{abstract}

\section{Introduction}

Recent advances in singing voice synthesis have made it increasingly easy to generate songs that imitate real singers. Such songs raise a question beyond generic AI-generated audio detection: \emph{who is AI singing as?} A DeepFake detector determines whether a candidate song is AI-generated~\citep{xie2024fsd, zang2024ctrsvdd, zhang2024svdd}, but not whose vocal identity it imitates. This distinction matters because an AI-generated song may differ from the target singer's real works in lyrics, melody, and accompaniment while still imitating their vocal identity. 

We study this problem as \textbf{real--synthetic singer verification}. Given real reference vocals from a target singer and a candidate vocal, the goal is to determine whether they represent the same singer identity. Unlike closed-set singer identification~\citep{desblancs2024real}, the target identity is specified through reference recordings. Our setting further crosses the real--synthetic boundary: real references are compared with synthetic vocals. We find a substantial \textbf{real--synthetic identity gap}: pretrained speaker- and singer-verification models that perform well on real singing can fail severely on AI-generated vocals. On our benchmark, their real--synthetic AUCs range from 0.36 to 0.58, with several models falling below random ranking despite much stronger real--real verification. 

This failure suggests a systematic identity mismatch. A converted vocal originates from a source singer but is transformed toward an intended target singer, potentially retaining residual source-identity cues. Consequently, even when humans perceive the converted vocal as the intended target singer, pretrained models may remain more strongly associated with the source singer. This potential mismatch may explain the poor real--synthetic verification performance of pretrained models.

This gap motivates our central question: \textbf{can explicit real–synthetic supervision bridge the mismatch between real references and synthetic target vocals?} 
To study this question, we construct a benchmark that tracks the source singer, intended target singer, source content, and synthesis condition of each generated vocal. We then adapt pretrained speaker-verification encoders using mixed real and synthetic singer supervision with a standard contrastive triplet objective. By comparing real-only adaptation with mixed real–synthetic adaptation under matched training conditions, we examine whether explicit cross-domain supervision provides benefits beyond ordinary adaptation from speech to singing.

Specifically, our evaluation first measures real–real and real–synthetic verification on held-out source recordings. We further evaluate on Zero-day AI Songs collected online, covering target singers unseen during post-training and generation checkpoints, model families, and post-processing conditions unknown to us. Together, these evaluations characterize not only how much mixed real–synthetic supervision reduces the identity gap, but also how much of that improvement survives increasingly realistic distribution shifts.

In the broader singer-timbre misuse-detection setting, target-singer verification provides evidence complementary to AI-generation detection. \framework focuses on the former: given real target-singer references, it estimates whether a candidate vocal matches the target identity. We treat AI-generation detection as a separate source of complementary evidence and report its performance and combination with \framework only in the Appendix. 
In brief, our main study focuses on the \textbf{real--synthetic singer-identity gap}: how it arises, whether mixed real--synthetic supervision can reduce it, and how well this improvement transfers to Zero-day AI songs.

\section{Preliminaries}
\label{sec:pre}

\subsection{Motivation and Threat Model}

Recent advances in singing voice synthesis and singing voice conversion have made it possible to generate songs that closely imitate the vocal timbre of real singers. Such AI-generated songs are increasingly shared on social-media platforms under labels such as “AI Stefanie Sun” and “AI Jay Chou.” When the target singer has not authorized the use of their voice, these songs may create copyright-related, personality-right, and attribution concerns.
Existing AI-song detection primarily asks whether a vocal is AI-generated. However, detecting AI generation alone does not answer a second question that is central to singer-timbre misuse: \emph{whose voice is AI singing as?} 

We consider an adversary who uses an AI singing voice generation model to synthesize a song that imitates the timbre of a target singer. The generated song may contain lyrics, melody, and accompaniment different from the singer's real works and may be distributed through social-media or music-sharing platforms. 

The defender is given a candidate vocal and real reference songs from a claimed target singer, without assuming that the candidate is known to be AI-generated. Given these references, our goal is to determine whether the candidate matches the claimed singer's vocal identity. This task is complementary to AI-generation detection; we focus on target-singer verification and treat DeepFake detection only as complementary evidence analyzed in~\autoref{sec:deepfake_baselines}.

Formally, we denote a vocal segment by $\mathbf{x}^{d}_{s,i}$, where $d \in \{\mathrm{r},\mathrm{ai}\}$ denotes the domain ($\mathrm{real}$ or $\mathrm{ai}$), $s$ denotes the singer identity, and $i$ denotes the song segment. Given real reference vocals from a target singer $s$, our verifier determines whether a candidate vocal represents the same singer identity. We formulate this task as \textbf{real--synthetic singer verification}. 
Unlike conventional singer verification, which compares real recordings, our setting considers identity matching across the real--synthetic boundary. This boundary introduces a substantial domain gap: an AI-generated vocal may preserve residual characteristics of its source singer while perceptually resembling its target singer. Our study therefore focuses on characterizing this real--synthetic identity gap, reducing it through real--synthetic supervision, and evaluating whether the improvement transfers to Zero-day AI songs. 

Note that our verifier does not determine whether a candidate is unauthorized, deceptive, or legally infringing. Rather, it provides singer-identity evidence that may support broader provenance, rights-management, moderation, or human-review workflows.

\subsection{Position to Related Work}

\mypara{DeepFake AI-song detection}
Recent work studied the detection of AI-generated music, including datasets and benchmarks such as FSD, SingFake, CtrSVDD, and SVDD Challenge \citep{xie2024fsd,zang2024singfake,zang2024ctrsvdd,zhang2024svdd,guragain2024speech,xie2026detect,rahman2025sonics}. These methods mainly determine whether a singing recording is bona fide or AI-generated.

However, they do not determine whose voice is being imitated. An AI song generated with a generic synthetic voice and an AI song imitating a well-known singer may both be classified as DeepFake audio. An existing AI-song DeepFake detector can provide a complementary AI-generation confidence alongside the singer-identity confidence produced by our method.

\mypara{Speak and singer verification}
Speaker and singer verification methods determine whether two recordings are produced by the same speaker or singer. Speaker-verification models compare enrollment and trial recordings using identity representations \citep{snyder2018x,desplanques2020ecapa,chen2022wavlm}, while singer-verification methods extend identity modeling to singing and cross-song comparisons \citep{regnier2012singer,torres2024singer}. 
These works provide the technical foundation for comparing vocal identity, but AI-generated songs are outside the scope of their study.

More recently, \citet{desblancs2024real} study singer identification in cloned songs, while 
\citet{salvi2025not} combine DeepFake triage with singer identification. However, neither directly addresses the real-to-synthetic singer-identity gap: \citet{desblancs2024real} evaluate a closed-set classifier trained on real songs, while \citet{salvi2025not} use test-time DeepFake triage to reduce singer-identification EER. In contrast, we explicitly train on real–synthetic singer pairs to bridge this identity gap and evaluate generalization to unseen songs.


\mypara{AI-song replication and style similarity}
Another line of research studies whether AI-generated music copies existing musical works. These methods usually focus on similarities in lyrics, melody, chord progression, rhythm, arrangement, fingerprints, or overall musical style~\citep{batlle2024towards,yin2022measuring,park2024quantitative}. 
These methods characterize relationships between musical works or styles. Our target variable is instead the identity represented by the singing voice.

Overall, our work formulates the problem as real-to-synthetic singer verification: real recordings provide the target-singer reference, and the detector estimates whether a candidate vocal represents the same singer identity. This identity evidence is complementary to, but independent of, evidence that the candidate itself is AI-generated.





\section{The Design of \framework}
\label{sec:design}

\begin{figure*}
    \centering
    \includegraphics[width=0.95\linewidth]{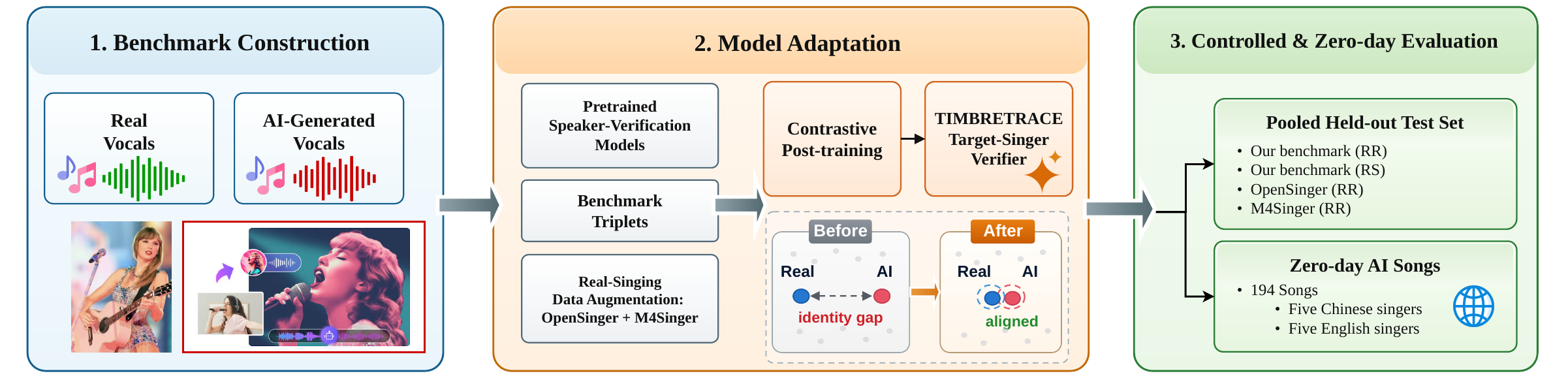}
    \caption{Overview of \framework. We construct a benchmark which supports contrastive post-training of pretrained speaker-verification models, followed by held-out and Zero-day evaluation.}
    \label{fig:workflow}
\end{figure*}

\framework is designed to study and reduce the identity-representation gap between real and synthetic singing, consisting of three phases: \textbf{benchmark construction}, \textbf{model adaption} and \textbf{evaluation}.
\autoref{fig:workflow} presents the overall workflow as follows.

\subsection{Benchmark Construction}
\label{sec:generation}

Phase 1 constructs a benchmark for real–synthetic singer verification. Existing datasets do not provide sufficient real–synthetic comparisons for determining whether an AI-generated song imitates the timbre of a specific singer. We therefore collect real recordings from multiple singers and construct corresponding AI-generated singing samples.

\mypara{Real and synthetic song construction}
We construct the benchmark using 44 distinct singers and
44 publicly released singer-specific conversion
checkpoints,\footnote{Sources:
\href{https://github.com/yxlllc/DDSP-SVC}{DDSP-SVC},
\href{https://github.com/justinjohn0306/so-vits-svc-4.0}{so-vits-svc 4.0},
\href{https://huggingface.co/comehu/COMEHU_RVCmodels}{COMEHU RVC models},
and \href{https://huggingface.co/QuickWick/Music-AI-Voices}{Music-AI-Voices}.}
with one checkpoint per singer.
The collection comprises two non-overlapping groups of
22 singers: an SVC group using so-vits-svc 4.0 or DDSP-SVC,
and an RVC group using retrieval-based voice conversion.

Before synthesis, we partition the singers into globally disjoint training, development, and test sets, and perform cross-singer conversion only within each split. Thus, source and target singer identities, source recordings, and singer-specific checkpoints do not overlap across splits, while both generator families remain represented across splits. This design evaluates generalization to unseen singers and singer-specific conversion checkpoints. Exact dataset statistics and split sizes are reported in~\autoref{sec:setup}.

We generate converted vocals from isolated dry lead vocals.
We retain non-overlapping 6-second segments containing
at least 3 seconds of voiced content in the real source
and apply the same temporal boundaries to its converted
versions.
Checkpoint provenance, vocal preprocessing, and segment
selection details are provided in
\autoref{app:benchmark_construction}.

\mypara{Same singer, different content}
A real song \(i\) from singer \(s\) is paired with an AI-generated song \(j\) produced using the checkpoint of singer \(s\), where the AI-generated sample is converted from a different source song (i.e., $i\neq j$). 
The two recordings therefore share the target singer identity but differ in lyrics and melody. This pair $(x^{r}_{s,i}, x^{ai}_{s,j})$ is treated as a positive example.
These \textbf{real--synthetic positive pairs} encourage the detector to match singer timbre without relying on shared song content. We additionally construct \textbf{real--real positive pairs} from two different real songs performed by the same singer to preserve the model's ability to recognize singer identity across different songs.

\mypara{Different singers, different content}
A real song from singer \(s\) is paired with an AI-generated song using the checkpoint of another singer \(t\), where \(s\neq t\), and the two recordings contain different songs. This pair $(x^{r}_{s,i}, x^{ai}_{t,j})$ is treated as a negative example.
These pairs form the primary \textbf{real--synthetic negatives}. We also construct \textbf{real--real negative pairs} from real songs performed by different singers.

\mypara{Tuple construction}
From the comparison pool, we construct training triplets that supervise singer identity both within and across the real–synthetic boundary, using the four pair types described above: \textbf{real--real positive}, \textbf{real--synthetic positive}, \textbf{real--real negative}, and \textbf{real--synthetic negative}.
A triplet consists of an anchor, a positive sample with the same singer, and a negative sample with a different singer: 
\[ \left( x^r_{s,i}, x^{d^+}_{s,j}, x^{d^-}_{t,k} \right), \qquad d^+, d^- \in \{r, ai\}, \quad s \neq t, \] where the superscripts \(r\) and \(ai\) denote real and AI-generated vocals, respectively; \(s\) and \(t\) denote singer identities; and \(i,j,k\) denote song segments. 

The triplets can be divided into two groups: \textbf{real-only triplets} contain exclusively real vocals and provide conventional singer verification (i.e., $d^+=d^-=r$); 
\textbf{real-synthetic triplets} contain at least one synthetic vocal, teaching the model to associate real singer references with synthetic vocals of the same target singer and distinguish those of different target singers. Triplets are sampled without requiring content alignment. We separately construct content-aligned negatives for the diagnostic analysis in~\autoref{sec:ablation}.
This decomposition allows us to examine the contribution of real--synthetic supervision. In our benchmark, real-only triplets provide conventional singer-verification supervision, while real-synthetic triplets provide explicit real--synthetic supervision.

\subsection{Model Adaption}
\label{sec:detection}

Phase 2 adapts pretrained speaker-verification models to real--synthetic singer verification. Rather than introducing a new encoder architecture, we use a standard contrastive post-training setup to study the effect of real--synthetic supervision. 
Our methodology follows three \textit{simple yet effective} design principles.

\mypara{Speech-to-singing transfer learning}
We initialize \framework{} from pretrained speaker-verification models (hereafter referred to as \textbf{pretrained model}), which provide general speaker-identity representations learned from larger speech corpora. Because speaking and singing share identity-related characteristics of the same voice-production system, these models provide a strong starting point for singer verification while allowing us to study their limitations on synthetic singing. 

Formally, $f_\theta$ denotes the encoder initialized from the pretrained model. We perform full-parameter post-training, updating all parameters $\theta$ to adapt to singing voices and the real--synthetic boundary.

\mypara{Contrastive post-training}
We post-train the encoder using the triplets constructed in \autoref{sec:generation}. The reference is a real vocal, while the positive and negative samples may be real or AI-generated. Consequently, the benchmark provides both real-only triplets and real--synthetic triplets.

Given a triplet \( (x^r_{s,i}, x^{d^+}_{s,j}, x^{d^-}_{t,k}) \), we obtain $\ell_2$-normalized embeddings using the encoder $f_\theta$: 
\begin{equation} 
\mathbf{z}^r_{s,i} = \frac{f_\theta(x^r_{s,i})} {\|f_\theta(x^r_{s,i})\|}, 
\mathbf{z}^{d^+}_{s,j} = \frac{f_\theta(x^{d^+}_{s,j})} {\|f_\theta(x^{d^+}_{s,j})\|}, 
\mathbf{z}^{d^-}_{t,k} = \frac{f_\theta(x^{d^-}_{t,k})} {\|f_\theta(x^{d^-}_{t,k})\|}. 
\end{equation}
We then compute the positive and negative cosine similarities as 
\begin{equation} 
s^+ = (\mathbf{z}^r_{s,i})^\top \mathbf{z}^{d^+}_{s,j}, \qquad s^- = (\mathbf{z}^r_{s,i})^\top \mathbf{z}^{d^-}_{t,k}. 
\end{equation}
Here, \(s^+\) measures the similarity between the real reference and
a positive sample with the same singer identity, whereas \(s^-\)
measures its similarity to a negative sample with a different singer
identity. The positive and negative samples may be either real or
AI-generated.

Let \(s_n^+\) and \(s_n^-\) denote the positive and negative
similarities for the \(n\)-th triplet in a batch of size \(B\). The encoder is optimized with a soft-margin triplet contrastive objective: 
\begin{equation}
    \mathcal{L}_{\mathrm{con}}
    =
    \frac{1}{B}
    \sum_{n=1}^{B}
    \tau \log \left(
        1 + \exp\left(
            \frac{s_n^- - s_n^+ + m}{\tau}
        \right)
    \right),
    \label{eq:contrastive_loss}
\end{equation}
where $m$ is the similarity margin, and $\tau > 0$ controls the smoothness of the objective. 
The loss encourages samples with the same singer to be more similar than samples with different singers, including comparisons that cross the real--synthetic boundary.

\mypara{Real-only singer supervision}
We additionally construct real-only triplets from OpenSinger~\citep{opensinger} and M4Singer~\citep{m4singer}: \( (x^r_{s,i}, x^r_{s,j}, x^r_{t,k}), i \neq j, s \neq t. \) Together with the real-only triplets from our benchmark, these samples provide singer-domain adaptation without synthetic identity supervision and increase singer diversity. 

This separation allows us to distinguish ordinary adaptation to real singing from adaptation involving synthetic vocals. In~\autoref{sec:ablation}, we therefore compare \emph{real-only} supervision, \emph{real--synthetic} supervision, and their combination under matched training conditions, testing whether explicit real--synthetic supervision provides benefits beyond conventional singer adaptation.

\subsection{Controlled and Zero-day Evaluation}

We evaluate \framework{} on a controlled held-out benchmark as well as Zero-day AI Songs.

\mypara{Benchmark testing}
The held-out test set contains real--real (RR) and
real--synthetic (RS) pairs from our benchmark, together with RR pairs from OpenSinger and M4Singer.
Our benchmark uses globally singer-disjoint splits:
both source and target singers, along with their
singer-specific conversion checkpoints, are excluded from post-training.
OpenSinger and M4Singer also use singer-disjoint
partitions.
We report performance on each of the four subsets and on their pooled trials.

\mypara{Zero-day AI song testing} 
We further evaluate on AI songs collected from online platforms such as YouTube. All of the singers and songs are unseen during post-training, while the generation systems and post-processing are unknown. We refer to this setting as \emph{Zero-day AI Song
testing}. 
Each candidate is compared with real references from its target singer using the same preprocessing pipeline. This setting evaluates whether improvements learned from real--synthetic supervision transfer to unseen singers and real-world AI songs.

\section{Evaluation}
\label{sec:eval}

\subsection{Experimental Setup}
\label{sec:setup}
\mypara{Datasets and Models}
We use three complementary data sources:
(1) our benchmark from \autoref{sec:generation},
covering 44 distinct singers, 220 source recordings, and 2060 AI-generated versions (66,679 segments; 111.13 hours)

(2) the real-singing datasets OpenSinger~\citep{opensinger}
(76 singers, 1,133 recordings, 22,050 segments; 34.50 hours)
and M4Singer~\citep{m4singer}
(20 singers, 699 recordings, 15,440 segments; 24.85 hours);
and (3) an external set collected from online platforms,
with five Chinese-language and five English-language
singers absent from post-training.
The external set contains 100 real and 94 AI-generated
recordings (1,933 six-second segments; 3.22 hours).

We evaluate ten pretrained models.
The 16-kHz speaker models are ERes2Net~\citep{chen2023enhanced},
CAM++~\citep{wang2023cam++},
ECAPA-TDNN~\citep{desplanques2020ecapa},
WavLM+ECAPA~\citep{chen2022wavlm,desplanques2020ecapa},
and a GE2E-trained speaker encoder~\citep{wan2018generalized}.
The 44.1-kHz singer models are CONT, CONT-VC, BYOL,
UNIF, and VICReg~\citep{torres2024singer}, which share
an EfficientNet-B0 encoder but use different self-supervised objectives.

Validated on OpenSinger and M4Singer,
we select ERes2Net, CAM++, and ECAPA-TDNN for post-training.
We fine-tune their full encoders on the same training data
with a soft-margin triplet objective ($m=0.1$, $\tau=0.07$)
and AdamW (learning rate $10^{-5}$, weight decay $10^{-4}$,
batch size 16 triplets).
Training lasts 10 epochs, with one epoch of linear warmup
followed by cosine learning-rate decay.
For CAM++ and ECAPA-TDNN, we freeze batch normalization
running statistics but train the affine parameters to
stabilize adaptation with small batches.
We select checkpoints on the dev set.
For comparison, we also train each model with the standard AAM-Softmax loss~\citep{deng2019arcface} under the same settings instead of our triplet contrastive objective.

\mypara{Data splits}
For our benchmark, we partition singers before synthesis
and triplet construction.
Each of the two non-overlapping 22-singer groups is split
into 14 training, 4 development, and 4 test singers,
resulting in 28/8/8 globally disjoint singers overall.
Each singer has one conversion checkpoint, which is
assigned to the same split as that singer.
Both source and target singers in every conversion
belong to the same split.
Consequently, singer identities, singer-specific
checkpoints, and source recordings are disjoint across
training, development, and testing.
Generator families remain represented across splits.

For OpenSinger and M4Singer, we also use singer-disjoint
partitions.
The training/development/test splits contain
46/15/15 singers for OpenSinger and 12/4/4 singers
for M4Singer.
Training triplets and evaluation pairs are constructed
exclusively from recordings within their assigned split.

\mypara{Evaluation Metrics}
We evaluate performance using equal error rate (EER), area under the ROC curve (AUC), and true positive rate at a 1\% false acceptance rate (TPR@1\%FAR); lower EER and higher AUC and TPR@1\%FAR are better. For post-trained models, we report the mean over three training seeds, which vary triplet sampling and data order; evaluation pairs are fixed across seeds.

\subsection{Experimental Results}
\mypara{Pretrained model selection}
We evaluate ten pretrained embedding models on OpenSinger and M4Singer real--real singer verification pairs under different-song and same-song conditions. All models are evaluated without task-specific fine-tuning, with audio resampled to each model's required rate.
As shown in \autoref{tab:singer_verification}, ERes2Net, CAM++, and ECAPA-TDNN achieve the three lowest EERs and highest AUCs across all four settings. Their different-song EERs are 8.2\%, 11.1\%, and 14.6\% on OpenSinger, and 10.0\%, 13.0\%, and 16.3\% on M4Singer, respectively. ERes2Net has the lowest EER and highest AUC throughout; on same-song pairs on M4Singer, CAM++ has the highest TPR@1\%FAR (74.5\% versus 74.0\% for ECAPA-TDNN and 72.0\% for ERes2Net). We select these three models for post-training based on their strong real-singing verification performance.

\begin{table*}[t]
\centering
\small
\setlength{\tabcolsep}{3.5pt}
\renewcommand{\arraystretch}{1.0}

\resizebox{\textwidth}{!}{%
\begin{tabular}{@{}lc
ccc@{\hspace{10pt}}
ccc@{\hspace{14pt}}
ccc@{\hspace{10pt}}
ccc@{}}
\toprule
& & \multicolumn{6}{c}{\textbf{OpenSinger}}
  & \multicolumn{6}{c}{\textbf{M4Singer}} \\
\cmidrule(lr){3-8}
\cmidrule(lr){9-14}

\textbf{Model} & \textbf{SR (kHz)}
& \multicolumn{3}{c}{\textbf{Different Song}}
& \multicolumn{3}{c}{\textbf{Same Song}}
& \multicolumn{3}{c}{\textbf{Different Song}}
& \multicolumn{3}{c}{\textbf{Same Song}} \\
\cmidrule(lr){3-5}
\cmidrule(lr){6-8}
\cmidrule(lr){9-11}
\cmidrule(lr){12-14}

&
& EER $\downarrow$ & AUC $\uparrow$ & TPR $\uparrow$
& EER $\downarrow$ & AUC $\uparrow$ & TPR $\uparrow$
& EER $\downarrow$ & AUC $\uparrow$ & TPR $\uparrow$
& EER $\downarrow$ & AUC $\uparrow$ & TPR $\uparrow$ \\
\midrule

\rowcolor{black!5}
\textbf{ERes2Net}
& 16
& \textbf{8.2}  & \textbf{0.968} & \textbf{75.3}
& \textbf{4.8}  & \textbf{0.989} & \textbf{90.3}
& \textbf{10.0} & \textbf{0.953} & \textbf{56.0}
& \textbf{5.0}  & \textbf{0.984} & 72.0 \\

\rowcolor{black!5}
\textbf{CAM++}
& 16
& 11.1 & 0.953 & 67.5
& 5.8  & 0.983 & 85.4
& 13.0 & 0.934 & 39.0
& 6.0  & 0.977 & \textbf{74.5} \\

\rowcolor{black!5}
\textbf{ECAPA-TDNN}
& 16
& 14.6 & 0.923 & 58.4
& 10.1 & 0.960 & 75.1
& 16.3 & 0.906 & 44.8
& 8.5  & 0.965 & 74.0 \\
\midrule

CONT
& 44.1
& 19.3 & 0.883 & 18.8
& 14.3 & 0.929 & 37.9
& 22.7 & 0.847 & 18.3
& 15.5 & 0.931 & 41.0 \\

CONT-VC
& 44.1
& 22.2 & 0.848 & 15.8
& 17.8 & 0.904 & 32.6
& 24.5 & 0.834 & 13.3
& 16.0 & 0.908 & 24.5 \\

BYOL
& 44.1
& 22.2 & 0.856 & 24.7
& 15.1 & 0.922 & 47.9
& 22.8 & 0.854 & 13.3
& 19.0 & 0.914 & 38.5 \\

WavLM+ECAPA
& 16
& 24.2 & 0.834 & 28.2
& 17.6 & 0.910 & 48.5
& 18.0 & 0.881 & 15.5
& 10.5 & 0.940 & 37.5 \\

UNIF
& 44.1
& 24.7 & 0.817 & 8.7
& 20.4 & 0.868 & 18.5
& 29.8 & 0.756 & 13.8
& 22.0 & 0.853 & 24.5 \\

VICReg
& 44.1
& 32.5 & 0.737 & 6.8
& 29.5 & 0.781 & 13.7
& 37.2 & 0.698 & 7.5
& 31.0 & 0.782 & 17.5 \\

GE2E
& 16
& 33.2 & 0.738 & 14.2
& 23.9 & 0.840 & 34.3
& 28.7 & 0.787 & 12.5
& 16.0 & 0.912 & 51.0 \\

\bottomrule
\end{tabular}%
}

\caption{Singer-verification performance of pretrained
models on OpenSinger and M4Singer.
EER and TPR@1\%FAR (TPR) are reported in percentages.
Bold values indicate the best result in each column;
shaded rows indicate the selected models.}
\label{tab:singer_verification}
\end{table*}

\mypara{Benchmark testing}
\autoref{tab:mixed_test} reports singer verification on four
test subsets: 4,800 real--real (RR) and 4,800 real--synthetic
(RS) trials from our benchmark, 3,250 RR trials from OpenSinger,
and 2,218 RR trials from M4Singer. We compute overall EER and
AUC by pooling the scores and labels of all 15,068 trials.
We evaluate ten pretrained models and compare \framework{}
with AAM-Softmax adaptation on ERes2Net, CAM++, and ECAPA-TDNN.

All three selected pretrained backbones perform worse on RS
than on RR within our benchmark. EER rises from 16.33\% on RR
to 25.83\% on RS for ERes2Net, from 16.38\% to 25.29\% for
CAM++, and from 12.58\% to 22.00\% for ECAPA-TDNN.
These differences correspond to an RR--RS gap of
8.91--9.50 percentage points. RS AUC is also lower than RR
AUC for each backbone.

\framework{} improves EER and AUC over pretraining on all four
subsets for each selected backbone. On RS trials, EER falls
from 25.83\% to 13.88\% for ERes2Net, from 25.29\% to 13.50\%
for CAM++, and from 22.00\% to 14.00\% for ECAPA-TDNN.
RR EER also decreases for all three, and the remaining RR--RS
gap narrows to 2.92--4.26 percentage points. These gains hold
on benchmark singers and singer-specific conversion checkpoints
excluded from post-training. CAM++ achieves the lowest RS EER
(13.50\%), while ECAPA-TDNN achieves the highest RS AUC
(0.9333). Across all pooled trials, ERes2Net achieves both the
lowest EER (9.94\%) and the highest AUC (0.9633).

AAM-Softmax also improves over pretraining. For all three
backbones, \framework{} achieves lower EER and higher AUC
than AAM-Softmax on our benchmark's RR and RS subsets and
in the pooled evaluation. Its largest RS EER advantage is
for CAM++, with 13.50\% for \framework{} versus 17.71\% for AAM-Softmax, a difference of 4.21 percentage points.
On OpenSinger and M4Singer, AAM-Softmax achieves lower RR EER than \framework{} for all three backbones.

\begin{table*}[htbp]
\centering
\small
{
\begin{tabular}{l cc cc cc cc cc}
\toprule
& \multicolumn{2}{c}{Our benchmark (RR)}
& \multicolumn{2}{c}{Our benchmark (RS)}
& \multicolumn{2}{c}{OpenSinger (RR)}
& \multicolumn{2}{c}{M4Singer (RR)}
& \multicolumn{2}{c}{Overall (pooled)} \\
\cmidrule(lr){2-3}
\cmidrule(lr){4-5}
\cmidrule(lr){6-7}
\cmidrule(lr){8-9}
\cmidrule(lr){10-11}
Model
& EER $\downarrow$ & AUC $\uparrow$
& EER $\downarrow$ & AUC $\uparrow$
& EER $\downarrow$ & AUC $\uparrow$
& EER $\downarrow$ & AUC $\uparrow$
& EER $\downarrow$ & AUC $\uparrow$ \\
\midrule

\rowcolor{black!5}
\textbf{ERes2Net}
& 16.33 & 0.9096 & 25.83 & 0.8135
& 5.91 & 0.9755 & 8.03 & 0.9833
& 17.18 & 0.9104 \\
\rowcolor{black!5}
+ \framework
& \textbf{9.62} & \textbf{0.9648} & 13.88 & 0.9318
& 4.49 & 0.9839 & 4.78 & 0.9922
& \textbf{9.94} & \textbf{0.9633} \\
\rowcolor{black!5}
+ AAM-Softmax
& 10.00 & 0.9616 & 15.67 & 0.9184
& \textbf{3.69} & \textbf{0.9911}
& \textbf{4.15} & \textbf{0.9933}
& 10.47 & 0.9616 \\
\midrule

\rowcolor{black!5}
\textbf{CAM++}
& 16.38 & 0.9084 & 25.29 & 0.8119
& 8.80 & 0.9652 & 9.11 & 0.9729
& 18.69 & 0.8964 \\
\rowcolor{black!5}
+ \framework
& 10.58 & 0.9597 & \textbf{13.50} & 0.9330
& 6.65 & 0.9695 & 7.48 & 0.9839
& 10.94 & 0.9539 \\
\rowcolor{black!5}
+ AAM-Softmax
& 12.58 & 0.9439 & 17.71 & 0.8969
& 4.98 & 0.9830 & 6.58 & 0.9829
& 12.86 & 0.9429 \\
\midrule

\rowcolor{black!5}
\textbf{ECAPA-TDNN}
& 12.58 & 0.9480 & 22.00 & 0.8500
& 11.38 & 0.9484 & 9.65 & 0.9661
& 16.03 & 0.9147 \\
\rowcolor{black!5}
+ \framework
& 10.67 & 0.9609 & 14.00 & \textbf{0.9333}
& 6.89 & 0.9693 & 5.50 & 0.9888
& 10.76 & 0.9568 \\
\rowcolor{black!5}
+ AAM-Softmax
& 11.54 & 0.9556 & 15.92 & 0.9159
& 5.54 & 0.9763 & 5.14 & 0.9878
& 11.31 & 0.9521 \\
\midrule

CONT
& 24.75 & 0.8355 & 26.12 & 0.8034
& 17.42 & 0.9029 & 19.21 & 0.8971
& 27.77 & 0.8111 \\
CONT-VC
& 23.12 & 0.8326 & 22.50 & 0.8405
& 20.37 & 0.8717 & 19.21 & 0.8973
& 26.36 & 0.8043 \\
BYOL
& 26.29 & 0.7820 & 31.71 & 0.7112
& 23.08 & 0.8521 & 20.56 & 0.8884
& 31.90 & 0.7451 \\
WavLM+ECAPA
& 18.96 & 0.8770 & 36.17 & 0.6762
& 16.62 & 0.9025 & 8.12 & 0.9736
& 23.92 & 0.8321 \\
UNIF
& 26.38 & 0.8130 & 26.88 & 0.7951
& 23.57 & 0.8527 & 20.29 & 0.8889
& 29.16 & 0.7911 \\
VICReg
& 27.71 & 0.7978 & 28.17 & 0.7941
& 29.42 & 0.7921 & 22.45 & 0.8818
& 29.29 & 0.7579 \\
GE2E
& 31.25 & 0.7479 & 37.92 & 0.6595
& 27.94 & 0.7991 & 17.76 & 0.9031
& 30.87 & 0.7570 \\
\bottomrule
\end{tabular}%
}
\caption{Singer verification performance on our test set, reported for its four constituent subsets and overall. ``+\framework'' denotes the corresponding pretrained model after the proposed post-training. EER (\%) is lower-is-better; AUC is higher-is-better. Best results are bold; shaded rows indicate the selected models and their post-training results.}
\label{tab:mixed_test}
\end{table*}

\mypara{Source--target identity analysis}
We examine whether converted vocals retain source-singer
characteristics in the learned representations.
For each synthetic segment, we compute its mean cosine
similarity to real references from the source singer
and to those from the intended target singer.
A segment is source-favored when its mean source
similarity exceeds its mean target similarity.
All source-singer references come from recordings
different from the conversion input; we exclude the
entire input recording from reference selection.
We compare pretrained and \framework{}-adapted models
using the same 11,984 segment-level comparison trials
and reference recordings.

Before adaptation, mean target similarity exceeds mean
source similarity for all three backbones.
Nevertheless, individual trials can favor the source:
this occurs in 1,611/11,984 trials (13.44\%) for
ERes2Net, 1,695/11,984 (14.14\%) for CAM++, and
1,311/11,984 (10.94\%) for ECAPA-TDNN.
Thus, higher target similarity on average does not
imply consistent target preference across individual
synthetic segments.

\begin{figure*}[t]
    \centering

    \begin{minipage}[t]{0.34\linewidth}
        \vspace{0pt}
        \centering

        \includegraphics[
            width=\linewidth,
            height=3.2cm
        ]{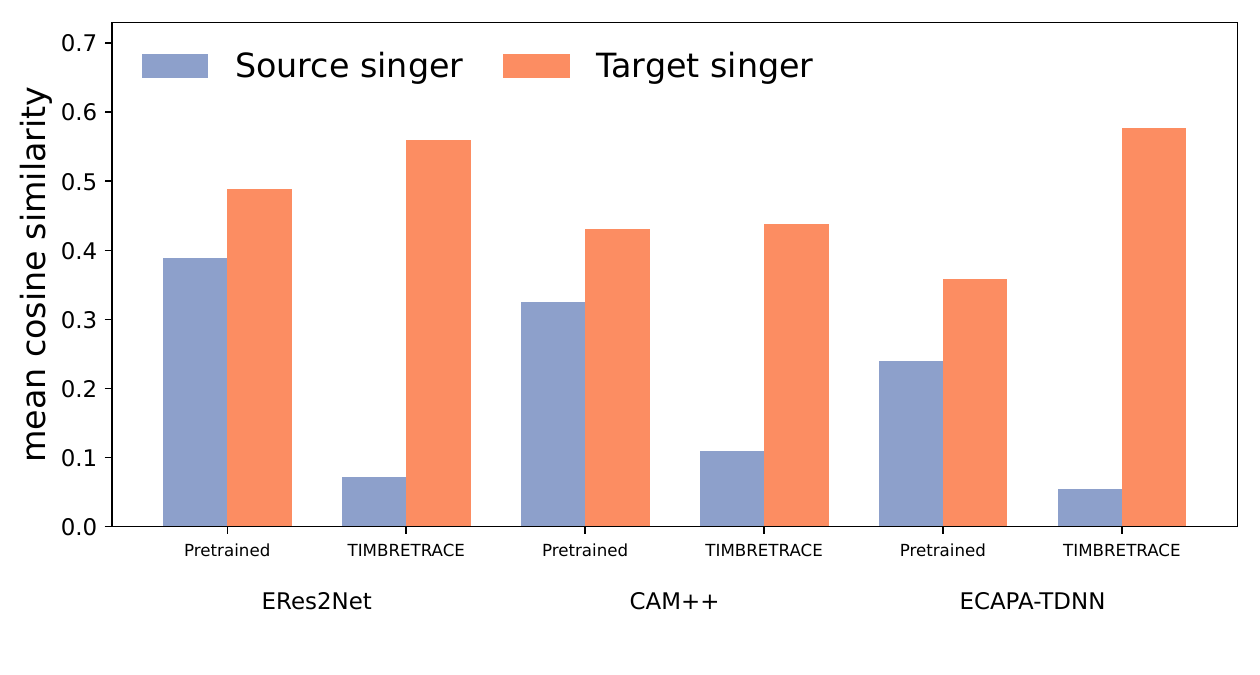}
        \par

        \setlength{\abovecaptionskip}{3pt}
        \setlength{\belowcaptionskip}{0pt}
        \caption{Source--target similarity
        before and after \framework{} post-training.}
        \label{fig:source_target_similarity}
    \end{minipage}%
    \hfill
    \begin{minipage}[t]{0.64\linewidth}
        \vspace{0pt}
        \centering
        \renewcommand{\arraystretch}{1.0}
        \setlength{\tabcolsep}{3pt}

        \resizebox{\linewidth}{!}{%
            \begin{tabular}{lccccccccc}
                \toprule
                & \multicolumn{3}{c}{Chinese}
                & \multicolumn{3}{c}{English}
                & \multicolumn{3}{c}{Overall} \\
                \cmidrule(lr){2-4}
                \cmidrule(lr){5-7}
                \cmidrule(lr){8-10}
                Model
                & EER $\downarrow$
                & AUC $\uparrow$
                & TPR $\uparrow$
                & EER $\downarrow$
                & AUC $\uparrow$
                & TPR $\uparrow$
                & EER $\downarrow$
                & AUC $\uparrow$
                & TPR $\uparrow$ \\
                \midrule
                ERes2Net
                & 20.00 & 0.8818 & 23.18
                & 18.61 & 0.9039 & 29.21
                & 19.05 & 0.8891 & 22.72 \\
                
                + \framework{}
               & \textbf{13.41} & \textbf{0.9375} & \textbf{53.18}
& \textbf{11.28} & \textbf{0.9533} & \textbf{46.86}
& \textbf{13.57} & \textbf{0.9399} & \textbf{44.69} \\
                \midrule
                
                CAM++
& 16.45 & 0.9077 & 37.73
& 19.68 & 0.8866 & 34.48
& 19.44 & 0.8920 & 34.08 \\
+ \framework{}
& \textbf{14.01} & \textbf{0.9412} & \textbf{50.00}
& \textbf{10.27} & \textbf{0.9590} & \textbf{43.61}
& \textbf{13.04} & \textbf{0.9466} & \textbf{45.98} \\
                \midrule
                
               ECAPA-TDNN
& 21.14 & 0.8594 & 28.41
& 18.66 & 0.8875 & 41.18
& 21.34 & 0.8600 & 26.37 \\
+ \framework{}
& \textbf{15.23} & \textbf{0.9284} & \textbf{49.09}
& \textbf{12.37} & \textbf{0.9428} & \textbf{43.61}
& \textbf{14.82} & \textbf{0.9295} & \textbf{44.27} \\

                \bottomrule
            \end{tabular}%
        }
        \par

        \vspace{8pt}
        \refstepcounter{table}
        \label{tab:unseen_singer_verification}

        \begingroup
            \setlength{\parindent}{0pt}
            \setlength{\parskip}{0pt}
            \raggedright
            Table~\thetable:
            Verification on Zero-day AI Songs.
            Overall metrics are recomputed from pooled
            within-language pair scores.
            EER and TPR@1\%FAR (TPR) are in \%;
            bold denotes improvement over the pretrained model.
            \par
        \endgroup
    \end{minipage}
\end{figure*}

After adaptation, the source-favored proportions decrease
to 54/11,984 (0.45\%), 438/11,984 (3.65\%), and
20/11,984 (0.17\%), respectively.
Mean source similarity decreases from 0.3894 to 0.0718
for ERes2Net, from 0.3247 to 0.1101 for CAM++, and
from 0.2391 to 0.0537 for ECAPA-TDNN.
Meanwhile, mean target similarity increases from
0.4885 to 0.5599, from 0.4312 to 0.4380, and
from 0.3583 to 0.5766, respectively
(\autoref{fig:source_target_similarity}).

These results show a shift toward the intended target identity on the analyzed segments, with fewer cases favoring the source singer.
This shift is consistent with improved real--synthetic verification, although it does not by itself establish the cause of the verification gains.

In human validation (\autoref{sec:human_validation}), 96\% of evaluated AI-generated vocals are perceived as more similar to the target than to the source. Pretrained representations, however, frequently favor the source. After \framework{} post-training, relative similarity shifts toward the target, substantially reducing this \textbf{human--model singer-identity mismatch} and helping explain conventional models' failures on AI-generated vocals.

\begin{figure*}[t]
    \centering
    \includegraphics[width=\textwidth]
    {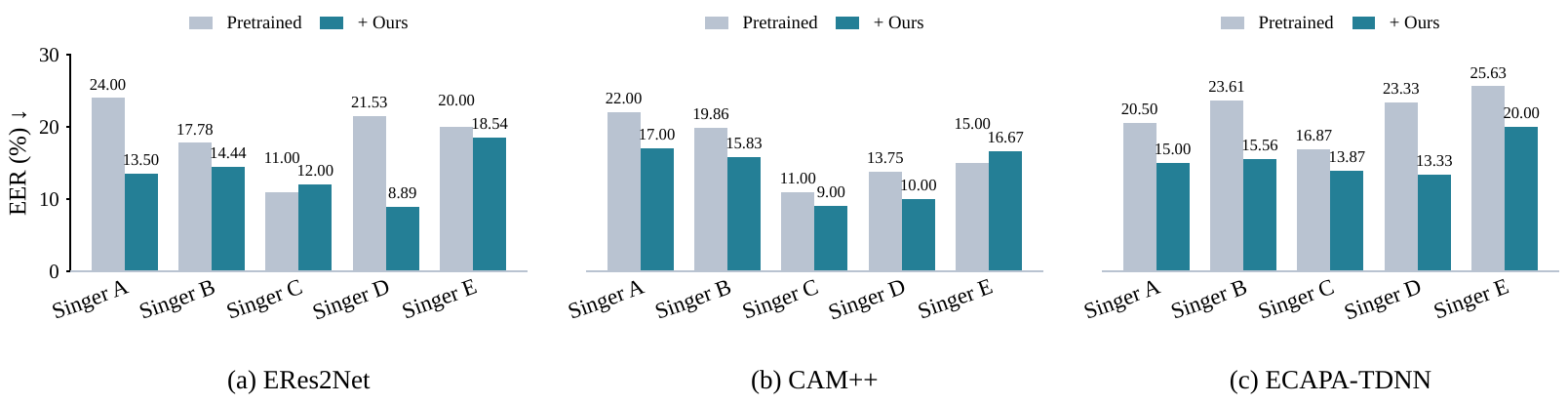}

    \smallskip
    \includegraphics[width=\textwidth]
    {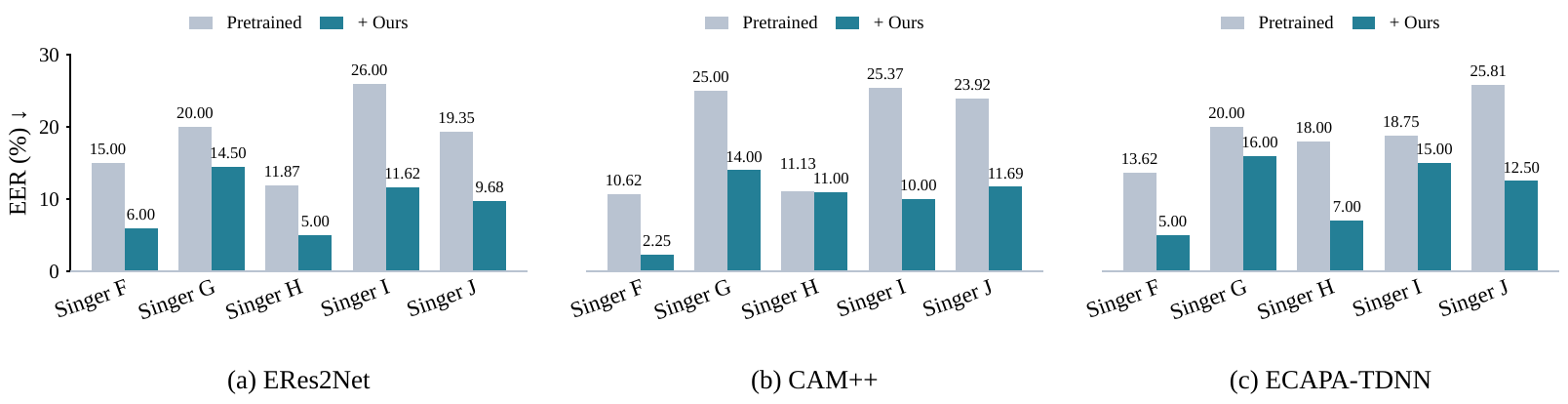}
    \caption{
    EER before and after post-training for ten unseen singers:
    five Chinese-language singers (top) and five
    English-language singers (bottom).
    EER and its corresponding threshold are computed
    separately for each reference singer.
    }
    \label{fig:unseen_singers_eer}
\end{figure*}

\mypara{Zero-day AI Song Testing}
\autoref{tab:unseen_singer_verification} reports real--synthetic (RS) singer
verification on externally collected Chinese- and English-language
AI songs. Each trial pairs a real reference with a synthetic vocal
from the same language group. In half of the 14,928 trials, the
intended target singer matches the reference singer. We report
metrics separately for each language and compute pooled metrics
by applying a common threshold sweep to all RS trial scores.

Post-training lowers EER and increases both AUC and TPR@1\%FAR
for all three backbones in each language. On the pooled trials,
EER decreases from 19.05\% to 13.57\% for ERes2Net, from 19.44\%
to 13.04\% for CAM++, and from 21.34\% to 14.82\% for ECAPA-TDNN.
At 1\% FAR, pooled TPR increases from 22.72\% to 44.69\% for
ERes2Net, from 34.08\% to 45.98\% for CAM++, and from 26.37\%
to 44.27\% for ECAPA-TDNN.
Thus, all three adapted models improve over their pretrained counterparts on unseen target singers. To isolate the contribution of synthetic supervision to these gains, \autoref{sec:ablation} compares the proposed adaptation with real-only adaptation.

\mypara{DeepFake detection} 
DeepFake detection provides the complementary AI-generation signal in our overall misuse-detection setting. We evaluate existing DeepFake detectors on both our benchmark and Zero-day AI Songs, with detailed results reported in Appendix~\ref{sec:deepfake_baselines}. The detectors perform strongly on our benchmark but degrade substantially on Zero-day AI Songs, indicating that AI-generation detection also faces generalization challenges in realistic unseen settings (\autoref{tab:joint_own}).

\subsection{Ablation Study}
\label{sec:ablation}
We conduct ablation studies to analyze the contributions of training-data construction.

\mypara{Effect of real--synthetic supervision}
We compare three adaptation settings under a matched optimization
budget for each backbone. \textbf{Real-only} uses all-real triplets,
\textbf{Real-synthetic} uses triplets with at least one synthetic vocal, and \textbf{Full} combines both types.
\autoref{tab:data_augmentation} reports EER on our benchmark and the external zero-day collection. 
On our benchmark, RS compares real references with synthetic candidates, and Overall pools RR and RS trials. The zero-day AI song evaluation includes RS trials only.

On our benchmark, Real-only adaptation reduces both RS and
overall EER relative to pretraining for all three models.
Real-synthetic and Full each reduce EER further, with
Full achieving the lowest EER for every model.
CAM++ shows the largest gain from Full over Real-only. Its RS
EER falls from 19.29\% to 13.50\%, and its overall EER falls
from 15.46\% to 11.83\%. Full also reduces RS EER from 17.00\%
to 13.88\% for ERes2Net and from 17.00\% to 14.00\% for
ECAPA-TDNN.

On zero-day evaluation, Real-synthetic adaptation accounts for most of the EER reduction relative to pretraining. 
Compared with Real-only, Full lowers EER by 0.58, 1.04, and 0.51 percentage points, respectively.
However, Full does not outperform Real-synthetic for CAM++ or ECAPA-TDNN. Full achieves the lowest zero-day RS EER for
ERes2Net (13.57\%), while Synthetic-containing achieves the
lowest for CAM++ (12.88\%) and ECAPA-TDNN (13.93\%).

\mypara{Effect of song-content alignment}
To examine whether aligning song content in negative pairs improves learning, we additionally construct pairs in which different singer timbres are applied to the same song, denoted as $(x^{r}_{s,i}, x^{ai}_{t,i})$.
We compare two matched training settings: \emph{reference-aligned} negatives share the reference's source recording and temporal window, whereas \emph{unaligned} negatives are randomly sampled. All other training conditions, including references, synthetic positives, negative target singers, conversion checkpoints, and training-set size, are held fixed.

\autoref{tab:content_alignment} reports overall performance
on our benchmark.Both alignment settings use a matched subset of the training data, so their absolute scores are not directly comparable to those in \autoref{tab:mixed_test} or
\autoref{tab:data_augmentation}. The overall results in
\autoref{tab:mixed_test} also include OpenSinger and M4Singer.

Unaligned sampling lowers overall EER for all three backbones,
by 0.73 percentage points for ERes2Net, 0.35 for CAM++, and
0.67 for ECAPA-TDNN. At 1\% FAR, however, the effect depends
on the backbone. Unaligned sampling raises TPR from 30.10\%
to 34.35\% for CAM++, while reference-aligned sampling yields
higher TPR for ERes2Net and ECAPA-TDNN. AUC favors unaligned
sampling for ERes2Net and CAM++ and is nearly identical for
the two ECAPA-TDNN settings (0.9490 versus 0.9486).
These results support unaligned sampling for overall EER,
while showing that the preferred setting at low FAR varies
across backbones.

\begin{table}[htbp]
\centering
\small
\begin{tabular}{@{}lrrr@{}}
\toprule
& \multicolumn{2}{c}{Own benchmark}
& \multicolumn{1}{c}{Zero-day} \\
\cmidrule(lr){2-3}\cmidrule(lr){4-4}
Training data & RS & Overall & RS \\
\midrule
ERes2Net
& 25.83 & 22.27 & 19.05 \\
+ Real-synthetic
& 14.96 & 12.58 & 14.04 \\
+ Real-only
& 17.00 & 13.83 & 14.15 \\
+ Full
& \textbf{13.88} & \textbf{11.69} & \textbf{13.57} \\
\midrule
CAM++
& 25.29 & 23.73 & 19.44 \\
+ Real-synthetic
& 14.42 & 12.94 & \textbf{12.88} \\
+ Real-only
& 19.29 & 15.46 & 14.08 \\
+ Full
& \textbf{13.50} & \textbf{11.83} & 13.04 \\
\midrule
ECAPA-TDNN
& 22.00 & 17.31 & 21.34 \\
+ Real-synthetic
& 14.25 & 12.83 & \textbf{13.93} \\
+ Real-only
& 17.00 & 14.12 & 15.33 \\
+ Full
& \textbf{14.00} & \textbf{12.17} & 14.82 \\
\bottomrule
\end{tabular}
\caption{Effect of triplet composition on EER (\%).
Overall pools RR and RS trials. Zero-day evaluate RS trials only. Bold marks the lowest EER per backbone and column.}
\label{tab:data_augmentation}
\end{table}

\begin{table}[t]
    \centering
    \small
    {
        \begin{tabular}{@{}lrrr@{}}
            \toprule
            & \multicolumn{3}{c}{Own benchmark (Overall)} \\
            \cmidrule(l){2-4}
            Setting & EER $\downarrow$ & AUC $\uparrow$
                    & TPR $\uparrow$ \\
            \midrule
            \multicolumn{4}{c}{\textbf{ERes2Net}} \\
            \midrule
            Reference-aligned & 11.88 & 0.9525 & \textbf{52.44} \\
            Unaligned & \textbf{11.15} & \textbf{0.9560} & 49.25 \\
            \midrule
            \multicolumn{4}{c}{\textbf{CAM++}} \\
            \midrule
            Reference-aligned & 14.35 & 0.9282 & 30.10 \\
            Unaligned & \textbf{14.00} & \textbf{0.9337}
                      & \textbf{34.35} \\
            \midrule
            \multicolumn{4}{c}{\textbf{ECAPA-TDNN}} \\
            \midrule
            Reference-aligned & 12.75 & \textbf{0.9490}
                              & \textbf{56.10} \\
            Unaligned & \textbf{12.08} & 0.9486 & 49.27 \\
            \bottomrule
        \end{tabular}
    }
     \caption{Effect of song-content alignment in synthetic negative sampling.
    EER and TPR@1\%FAR (TPR) are in \%;
    best results per model are bold.}
    \label{tab:content_alignment}
\end{table}

\begin{table}[t]
\centering
\footnotesize
\setlength{\tabcolsep}{3pt}
\begin{tabular}{@{}llrrr@{}}
\toprule
& & \multicolumn{2}{c}{AUC $\uparrow$}
& TPR (\%) $\uparrow$ \\
\cmidrule(lr){3-4}
Backbone & Training & $s=r$ & $s\ne r$ & at 1\% FAR \\
\midrule
ERes2Net & Real-only & 0.8881 & 0.9380 & 17.79 \\
         & Full & \textbf{0.9244} & \textbf{0.9461}
                & \textbf{30.29} \\
\midrule
CAM++ & Real-only & 0.8683 & 0.9188 & 16.12 \\
      & Full & \textbf{0.9230} & \textbf{0.9522}
             & \textbf{30.75} \\
\midrule
ECAPA-TDNN & Real-only & 0.8928 & 0.9312 & 29.46 \\
           & Full & \textbf{0.9267} & \textbf{0.9459}
                  & \textbf{38.08} \\
\bottomrule
\end{tabular}
\caption{Controlled RS verification. AUC groups negatives by
source ($s$) and reference ($r$) singer identity.
TPR uses the overall test RS FAR.}
\label{tab:source_reference_match}
\end{table}

\mypara{RS verification by source--reference identity match}
We compare Real-only and Full adaptation on the held-out
mixed RS test set. For each negative trial, the intended
target differs from the reference singer. We group these
trials by whether the source singer matches the reference
singer ($s=r$) or differs from it ($s\ne r$). Both subgroup
AUCs use the same positive trials.

As shown in \autoref{tab:source_reference_match}, Real-only
yields lower AUC for $s=r$ than for $s\ne r$ across all three
backbones. Full improves AUC in both groups, with a larger
gain for $s=r$ in each case. For example, CAM++ gains 0.0547
in AUC when the source matches the reference and 0.0334 when
they differ. Full therefore narrows the AUC gap between the
two groups, although source-matched negatives remain harder
to distinguish from positive trials.

We also report TPR under an overall test RS FAR cap of 1\%.
For each checkpoint, we select one threshold on the overall
test RS ROC curve and apply it to both negative groups.
Under this common FAR constraint, Full increases TPR over
Real-only by 12.50 percentage points for ERes2Net, 14.63
for CAM++, and 8.62 for ECAPA-TDNN.

\section{Conclusion}
We study singer-timbre misuse from a perspective beyond DeepFake detection: \emph{who is AI singing as?} 
We formulate this problem as \textbf{real--synthetic singer verification} and reveal a substantial identity gap in pretrained verification models, whose representations can favor the source singer even when converted vocals are perceived as the intended target. To reduce this gap, we developed \framework{}, which introduces explicit real--synthetic singer supervision into pretrained verification models. Our experiments show that this supervision provides substantial gains beyond adaptation to real singing alone, while Zero-day evaluation shows that these gains transfer to unseen singers and externally sourced AI songs.

\subsection*{AI use statement}

We used generative AI tools in two ways. First, we used AI-based voice-generation and voice-conversion models to construct the synthetic singing data required for training and evaluation. Second, we used generative AI tools to assist with language editing, including improving the grammar, clarity, conciseness, and presentation of the manuscript. The research problem, methodology, experimental design, implementation, analysis, and scientific conclusions were developed and verified by the authors. All AI-generated data and AI-assisted text were reviewed by the authors for consistency with the intended experimental design and technical content. We take full responsibility for the final content of this work, including text, claims or artifacts produced with the aid of generative AI.

\subsection*{Ethics Statement} 

This work studies the detection of AI-generated vocals that imitate the timbre of real singers. Our synthetic data are generated solely for research on singer-timbre verification. We recognize that voice-generation technologies can be used for both legitimate creative purposes and unauthorized impersonation, and our method does not determine whether a particular use is authorized or constitutes legal infringement.
Instead, \framework{} provides acoustic evidence of target-singer likeness that may support broader moderation or review processes.
Our human evaluation is limited to perceptual judgments of singer-identity similarity and does not collect sensitive personal information from participants.

\bibliography{reference}
\bibliographystyle{icml2025}

\appendix
\section{Appendix}

\subsection{Human Validation of Singer Timbre}
\label{sec:human_validation}
For synthetic songs, the target label denotes the intended singer identity specified by the conversion checkpoint.
Because checkpoint identity does not guarantee perceptual identity preservation, we conduct a human validation study on 50 randomly selected generated songs. Three expert listeners (one co-author, two musical experts) independently identify the singer whose timbre each generated vocal most closely resembles (label 0 for the source singer, label 1 for the target singer). 
We assign a perceived singer label when at least two listeners agree.
For 48 of the 50 songs, the resulting perceived label matches the intended target identity.
The detailed sampled songs as well as the total ratings per anonymous expert are open-sourced in our supplement.
This evaluation provides a human validation of timbre similarity for the sampled songs.

\subsection{Benchmark Construction Details}
\label{app:benchmark_construction}

\mypara{Conversion checkpoints and provenance}
We collect 44 publicly released singer-specific conversion
checkpoints and their corresponding configuration files,
covering 44 distinct singers with one checkpoint per singer.
The collection comprises two non-overlapping groups:
22 singers associated with SVC checkpoints and
22 singers associated with RVC checkpoints.
Checkpoint sources are listed in
\autoref{sec:generation}.

Each group is partitioned into 14 training,
4 development, and 4 test singers before conversion,
yielding 28/8/8 singers and singer-specific checkpoints
across the training, development, and test splits.
We generate converted vocals only from source recordings
and target checkpoints assigned to the same split.
Thus, both source and target singer identities, as well
as singer-specific checkpoints, are disjoint across splits.
Generator families remain represented across splits.

We checked the training-data provenance of the collected
conversion checkpoints and verified that their training
recordings do not overlap with the recordings used
in our benchmark.

\mypara{Vocal preprocessing}
We process recordings as 44.1\,kHz stereo audio using
\texttt{audio-separator} version 0.47.0.\footnote{https://github.com/nomadkaraoke/python-audio-separator}
The pipeline removes instrumental accompaniment,
separates lead from backing vocals, and reduces
reverberation. The resulting dry lead vocals serve as the real recordings and as inputs to voice conversion.
The separator operates in FP32 with a normalization
threshold of 0.99 and an amplification threshold of 0.0.

\mypara{Segment selection}
We divide each real dry-vocal recording into
non-overlapping 6-second windows, discarding incomplete
trailing windows.
We estimate voiced activity using RMVPE on a mono
16\,kHz version of the source vocal, with an inference
threshold of 0.03.
A frame is considered voiced when its estimated
fundamental frequency is positive.
At a 10\,ms frame interval, we retain every complete
window containing at least 300 voiced frames,
corresponding to 3 seconds of voiced content.
We apply the same temporal boundaries to all converted
versions of each source recording to preserve
source-content alignment.
Segment selection depends only on voiced activity in
the real source, not on generated-audio quality
or verification scores.
Retained segments are stored as 6-second, 44.1\,kHz
mono PCM16 WAV files and resampled to the input rate
required by each verification backbone.
All segments and converted versions derived from
the same source recording belong to the same data split.

\subsection{Evaluation of Singing Deepfake Detection}
\label{sec:deepfake_baselines}

We evaluate two official CtrSVDD configurations~\citep{zang2024ctrsvdd,zhang2024svdd},
using LFCC \citep{sahidullah2015comparison} and raw-waveform ~\citep{tak2021end} front ends with an
AASIST-based back end~\citep{jung2022aasist}.
We use the released pretrained checkpoints without
additional training on our data. We test both models on our test set and the external online-song collection used for Zero-day evaluation. 
For this experiment, each audio sample is labeled as real or AI-generated, rather than evaluated through singer-verification pairs.

As shown in \autoref{tab:deepfake_detection}, both detectors
distinguish real from generated vocals on our benchmark with
AUCs above 0.99. RawNet achieves a lower EER than LFCC
(2.83\% versus 4.27\%) and a higher TPR at 1\% FAR
(91.77\% versus 86.85\%).
On the external zero-day collection, EER rises to 22.76\%
for RawNet and 35.00\% for LFCC. At 1\% FAR, RawNet detects
only 20.68\% of generated samples and LFCC detects 7.05\%.
Thus, both detectors lose sensitivity on externally collected
vocals at the same false-acceptance rate.

Deepfake detection and singer verification address complementary questions. A deepfake detector assesses whether a recording is AI-generated, whereas our verification task assesses whether its vocal identity matches a reference singer. Consequently, even accurate real-versus-generated classification does not identify whose vocal identity a generated recording resembles. We therefore evaluate these tasks separately; the present experiment does not measure the performance of a combined detection-and-verification system.

\begin{table}[htbp]
\centering
\footnotesize
\setlength{\tabcolsep}{3pt}
\begin{tabular}{@{}llrrr@{}}
\toprule
Test set & Baseline
& EER $\downarrow$
& AUC $\uparrow$
& TPR $\uparrow$ \\
\midrule
Our Test & LFCC   & 4.27 & 0.9938 & 86.85 \\
         & RawNet & 2.83 & 0.9968 & 91.77 \\
\midrule
Unseen AI singer & LFCC   & 35.00 & 0.7040 & 7.05 \\
         & RawNet & 22.76 & 0.8449 & 20.68 \\
\bottomrule
\end{tabular}
\caption{Real-versus-generated singing detection.
EER and TPR@1\%FAR (TPR) are percentages.}
\label{tab:deepfake_detection}
\end{table}

\subsection{Joint evaluation with deepfake detection}
We evaluate whether combining AI-generation detection with
target-singer verification identifies generated vocals that
match a reference singer.
We reuse the development-selected, post-trained ECAPA-TDNN
checkpoints evaluated in \autoref{tab:mixed_test} and pair them
with either LFCC+AASIST or RawNet+AASIST.
Both deepfake detectors use their official pretrained weights
without adaptation to our data.
For a candidate vocal $x$ and an real reference $r$,
we define the joint decision as
\[
\hat{y}(x,r)
=
\mathbb{I}\!\left[d(x)\geq\tau_{\mathrm{AI}}\right]
\mathbb{I}\!\left[v(x,r)\geq\tau_{\mathrm{ID}}\right],
\]
where higher $d(x)$ indicates stronger evidence of AI
generation and $v(x,r)$ is the cosine similarity between
the candidate and reference embeddings.

We evaluate on the in-house portion of the held-out test set
(Our benchmark). The evaluation contains 9,600 pairs, equally
distributed across four groups defined by candidate reality
(real or generated) and identity match (matching or
non-matching), with 2,400 pairs per group. Only generated
candidates matching the reference singer are positive examples.
The remaining three groups are negatives, including real
recordings of the reference singer.

We use the development split for checkpoint selection and
joint-threshold calibration. For calibration, we combine the
existing 4,800 RS pairs with 4,800 RR pairs constructed from
the same development split on our benchmark, yielding 2,400
pairs in each of the four groups. These pairs reuse development
recordings and do not form an independent calibration set.
After selecting the checkpoint and fixing both thresholds,
we evaluate the joint system on the held-out test split,
whose singer identities are disjoint from those in training
and development.

For the real--real branch, identity-matching pairs use
distinct segments from the same source recording,
whereas non-matching pairs use different singers.
Reference recordings with fewer than two real segments
are excluded from this branch.
These additional pairs form a separate calibration
manifest and do not alter the original data splits.
We jointly select $(\tau_{\mathrm{AI}},\tau_{\mathrm{ID}})$
to maximize development TPR subject to a pooled development
FPR of at most 2\%.
Ties are broken by lower FPR, then by higher
$\tau_{\mathrm{AI}}$, and finally by higher $\tau_{\mathrm{ID}}$.
We fix the selected thresholds for all test evaluations.

As shown in \autoref{tab:joint_own}, with thresholds calibrated
under a 2\% development FPR cap, ECAPA-TDNN paired with
RawNet+AASIST achieves a test TPR of 71.92\% at an observed
test FPR of 2.90\%. Paired with LFCC+AASIST, the same verifier
achieves a TPR of 62.88\% at an FPR of 2.90\%.
RawNet+AASIST thus gains 9.04 percentage points in TPR
with a 0.25 percentage-point increase in FPR.
The reported FPR pools all three negative groups.
At the benchmark's 25\% positive prevalence, precision is
88.38\% for RawNet+AASIST and 87.83\% for LFCC+AASIST.

These results support the feasibility of combining
AI-generation detection and target-singer verification
on the benchmark.
They do not establish joint-system generalization to
unseen online recordings or determine whether an
identified imitation is authorized.

\begin{table}[htbp]
\centering
\small
\setlength{\tabcolsep}{4pt}
\begin{tabular}{lrrr}
\toprule
Deepfake detector
& TPR $\uparrow$
& FPR $\downarrow$
& Precision $\uparrow$ \\
\midrule
LFCC+AASIST   & 62.88          & \textbf{2.90} & 87.83 \\
RawNet+AASIST & \textbf{71.92} & 3.15          & \textbf{88.38} \\
\bottomrule
\end{tabular}

\caption{
Joint evaluation on our benchmark using an AND rule with
post-trained ECAPA-TDNN.
Thresholds are calibrated on development data
(FPR $\leq 2\%$) and fixed for testing.
Values are in \%; positive prevalence is 25\%.
}
\label{tab:joint_own}
\end{table}

\balance

\subsection{Detailed Results on Zero-day AI Songs}
\label{sec:unseen_detailed}

\begin{figure*}[htbp]
    \centering
    \includegraphics[width=\textwidth,height=\textheight,keepaspectratio]
    {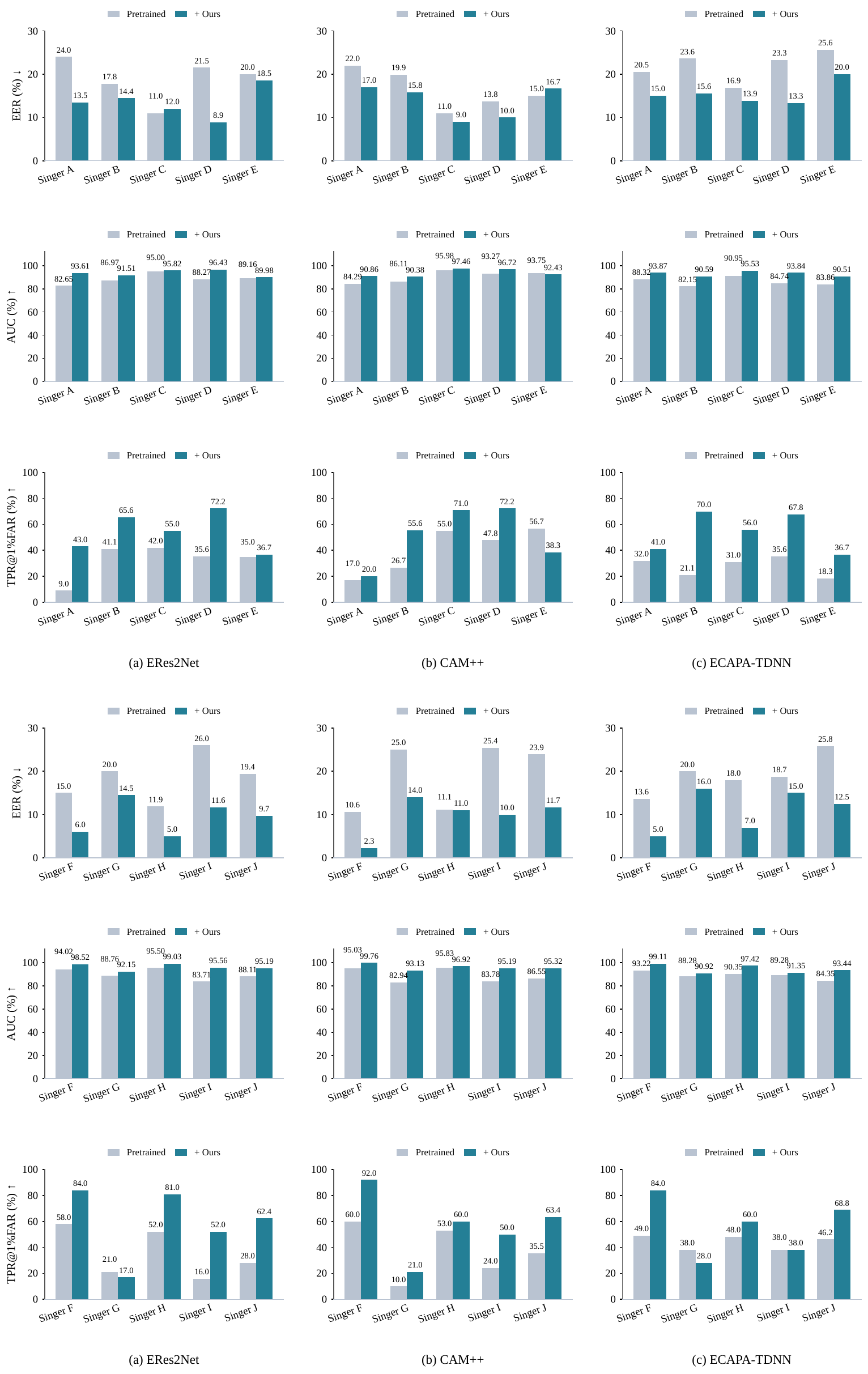}
    \caption{
    Verification performance before and after post-training
    for five unseen Chinese-language singers (top) and five unseen English-language singers (bottom).
    Metrics and thresholds are computed separately
    for each reference singer.
    }
    \label{fig:unseen_singer_verification_full}
\end{figure*}

\autoref{fig:unseen_singer_verification_full} reports
real--synthetic (RS) verification performance before and
after post-training for each of the ten unseen singers.
Singers A--E and F--J denote the Chinese- and
English-language groups, respectively.
We compute all three metrics separately for each reference
singer using only RS trials.
Across the 30 singer--backbone combinations, post-training
lowers EER in 28, increases AUC in 29, and improves
TPR@1\%FAR in 26, with one additional tie for TPR.

ECAPA-TDNN achieves lower EER and higher AUC for all ten
singers. ERes2Net lowers EER for nine singers and increases
AUC for all ten, while CAM++ improves both metrics for nine.
The largest EER reduction occurs for CAM++ on Singer I,
from 25.38\% to 10.00\%.
The two EER exceptions are ERes2Net on Singer C
(11.00\% to 12.00\%) and CAM++ on Singer E
(15.00\% to 16.67\%).
CAM++ on Singer E also exhibits the sole AUC decrease,
from 0.9375 to 0.9243.
These results show that improvements over pretraining
extend across most unseen singers rather than being
confined to a few identities.

Performance at 1\% FAR remains dependent on the singer
and backbone. For Singer D, TPR@1\%FAR increases for all
three backbones, with the largest gain for ERes2Net
(35.56\% to 72.22\%).
For Singer G, all three backbones achieve lower EER
and higher AUC, yet TPR@1\%FAR decreases from
21.00\% to 17.00\% for ERes2Net and from
38.00\% to 28.00\% for ECAPA-TDNN.
CAM++ improves on the same singer, from
10.00\% to 21.00\%.
Thus, improved overall discrimination does not guarantee
higher sensitivity at a strict false-acceptance rate
for every individual singer.

\end{document}